\documentclass[preprin,showpacs,preprintnumbers,eqsecnum,amsmath,amssymb]{revtex4}
\usepackage{dcolumn}
\usepackage[dvips]{epsfig}

\usepackage{amsmath}
\usepackage{changes}
\usepackage{ulem}
\usepackage[thicklines]{cancel}

\begin{document}
\baselineskip=0.8 cm
\title{\bf Chaotic motion of particles in the Kerr-Bertotti-Robinson black holes}

\author{Shangyun Wang$^{1,2}$\footnote{Corresponding author: sywang@hynu.edu.cn},
Xuan Zhou$^{3}$\footnote{xzhou@hnust.edu.cn},
Fen Long$^{4}$\footnote{lf@usc.edu.cn},
Songbai Chen$^{5,6}$\footnote{csb3752@hunnu.edu.cn},
Jiliang Jing$^{5,6}$ \footnote{jljing@hunnu.edu.cn}}

\affiliation{$^{\textit{1}}$College of Physics and Electronic Engineering, Hengyang Normal University, Hengyang 421002, China
\\ $^{\textit{2}}$Key Laboratory of Micro-nano Energy Materials and Application Technologies, University of Hunan Province and College of Physics and Electronic Engineering, Hengyang Normal University, Hengyang 421002, China
\\ $^{\textit{3}}$School of Physics and Electronic Science, Hunan University of Science and Technology, Xiangtan 411021, China
\\ $^{\textit{4}}$School of Mathematics and Physics, University of South China,
Hengyang, 421001, People's Republic of China
\\ $^{\textit{5}}$Department of Physics, Key Laboratory of Low Dimensional Quantum Structures
and Quantum Control of Ministry of Education, Synergetic Innovation Center for Quantum Effects and Applications, Hunan
Normal University,  Changsha, Hunan 410081, People's Republic of China
\\
$^{\textit{6}}$Center for Gravitation and Cosmology, College of Physical Science and Technology, Yangzhou University, Yangzhou 225009, People's Republic of China}

\begin{abstract}
\baselineskip=0.6 cm
\begin{center}
{\bf Abstract}
\end{center}

We investigate the motion of particles in the spacetime of a Kerr-Bertotti-Robinson (Kerr-BR) black hole, which is an exact Petrov type-D solution of the Einstein-Maxwell equations describing a rotating black hole immersed in a uniform Bertotti-Robinson electromagnetic field. By employing Poincar\'{e} sections, the maximum Lyapunov exponent, the fast Lyapunov indicator and bifurcation diagrams, we show that both the rotation and the electromagnetic field parameter affect the chaotic behavior of timelike particles in this black hole spacetime. As the rotation parameter or the electromagnetic field parameter increases, chaos in phase space first intensifies, then weakens and ultimately vanishes.
In addition, we find some self-similar fractal structures along the basin boundaries of attractors for the spacetime of a Kerr black hole immersed in a uniform Bertotti-Robinson electromagnetic field.
These results further elucidate the interplay among rotation, electromagnetic fields, and nonlinear dynamics, offering new insights into chaotic particle behavior in strong field gravity.

\end{abstract}
\maketitle

\newpage
\section{Introduction}

Chaos is a kind of unpredictable and seemingly random motion and plays an important part in nonlinear and non-integrable dynamical systems. In classical physics, chaos is most notably characterized by the extreme sensitivity of time evolution of a system to initial conditions,
whereby tiny differences between two trajectories that start from very close initial positions may grow rapidly at exponential rates, making long-term motion extremely difficult to predict~\cite{chaotic1,chaotic2,chaotic3,chaotic4}. However, chaos is ubiquitous---it not only endows nonlinear systems with many new characteristics that linear dynamical systems do not possess, but even exhibits completely different features from regular systems at the quantum level~\cite{quantum1,quantum2,quantum3,quantum4,quantum5}. Thus, there has been growing interest in studying chaotic dynamics in various physical fields, including black hole physics~\cite{blp1,blp2,blp3,blp4,blp5,blp6,blp7,blp8,blp9,blp10,blp11,blp12,blp13,blp14}.

Black holes are celestial objects predicted by general relativity and characterized by strong gravitational fields. In recent years, the existence of black holes has been further confirmed by astronomical observations, including gravitational waves~\cite{GW1,GW2,GW3} and black hole images~\cite{BLI1,BLI2,BLI3,BLI4,BLI5,BLI6}. Strong gravitational fields and nonlinear couplings can significantly amplify deviations from regular motion, thereby rendering black holes  important platforms for investigating chaotic motion of particles. It is well known that Einstein's field equations are highly nonlinear, yet several standard black hole solutions in General Relativity still retain hidden symmetries that ensure geodesic motion of particle is integrable and regular. For example, the existence of the Carter constant ensures the separability of the geodesic equations in Kerr and Kerr-Newman black hole spacetimes~\cite{Carter}. However, chaos can emerge in some black hole spacetimes with complicated geometrical structures or some additional interactions~\cite{chaos1,chaos2,chaos3,chaos4,chaos5,chaos6,chaos7,chaos8,chaos9,
chaos10,chaos11,chaos12}.

The study of chaotic dynamics in gravitational systems involving black holes has made significant progress and is becoming increasingly systematic and comprehensive, driven by the growing integration of black hole spacetime geometry, orbital dynamics and strong field nonlinear effects. Some representative relativistic systems with chaos include the trajectories of neutral or charged particles in multi-black-hole spacetimes~\cite{multibh1,multibh2,multibh3,multibh4,multibh5,multibh6,multibh7}, perturbed or deformed black hole spacetimes~\cite{pdbh1,pdbh2,pdbh3,pdbh4,pdbh5,pdbh6,pdbh7,pdbh8,pdbh9,pdbh10,pdbh11,pdbh12}, magnetized black hole spacetimes~\cite{mbh1,mbh2,mbh3,mbh4,mbh5,mbh6} and black ring and black string backgrounds~\cite{brbs1,brbs2,brbs3,brbs4,brbs5,brbs6,brbs7,brbs8,brbs9,brbs10,
brbs11,brbs12,brbs13}. Although the geodesic motion of neutral or charged particles in Kerr spacetime is integrable, spinning particles exhibit chaotic behavior in this spacetime~\cite{spin1,spin2,spin3,spin4,spin5,spin6,spin7,spin8}. The dynamical chaos of scalar particles nonminimally coupled to curvature invariants~\cite{scalar1,scalar2,scalar3}, black hole thermal chaos in the extended phase space~\cite{thermal chaos1,thermal chaos2,thermal chaos3,thermal chaos4,thermal chaos5,thermal chaos6,thermal chaos7} and the bound on chaos~\cite{chaos bound1,chaos bound2,chaos bound3,chaos bound4,chaos bound5,chaos bound6,chaos bound7,chaos bound8,chaos bound9,chaos bound10,chaos bound11,chaos bound12,chaos bound13,chaos bound14,chaos bound15,chaos bound16,chaos bound17,chaos bound18,chaos bound19,chaos bound20,chaos bound21,chaos bound22} have also been widely discussed. Moreover, orbits in non-integrable black hole spacetimes exhibit self-similar fractal structures~\cite{multibh1,pdbh12,scalar1,scalar2,scalar3}. These studies indicate that chaos is ubiquitous in non-integrable black hole spacetimes, and that particle dynamics can serve as a sensitive probe for black hole information and external fields.

A substantial body of observational evidence suggests that the supermassive black holes at the center of galaxies rotate and are surrounded by electromagnetic fields~\cite{Magnetic1,Magnetic2,rotation1,rotation2,rotation3,rotation4}. More recently, Podolsk\'{y} and Ovcharenko have successfully constructed a new class of exact solutions in Einstein's gravity describing rotating black holes immersed in an external uniform magnetic field, dubbed the Kerr-Bertotti-Robinson (Kerr-BR) spacetimes~\cite{kbrsolution1,kbrsolution2,kbrsolution3,kbrsolution4}. This spacetime geometry describes a Kerr black hole enveloped in an asymptotically uniform external magnetic field
aligned with its rotational axis, featuring an improved algebraic structure (Petrov type D) and more tractable properties. Unlike Kerr-Melvin black holes~\cite{kerr-melvin}, which incorporate a vertical magnetic field into the spacetime metric and are classified as Petrov type I, Kerr-BR black holes possess bounded ergoregions and maintain electromagnetic fields that remain finite and uniform asymptotically. These characteristics make the Kerr-BR spacetime a more realistic description of a black hole immersed in an external electromagnetic field. Consequently, this exact solution has attracted considerable attention in recent studies, including investigations of energy extraction via magnetic Penrose processes~\cite{kbree1,kbree2,kbree3}, analyses of black-hole shadows and optical appearances~\cite{kbrshadow1,kbrshadow2,kbrshadow3,kbrshadow4,kbrshadow5,kbrshadow6,kbrshadow7,
kbrshadow8}, thermodynamics of black holes~\cite{kbrThermodynamics1,kbrThermodynamics2,kbrThermodynamics3,kbrThermodynamics4}, extended black hole solutions~\cite{kbrextended solution1,kbrextended solution2,kbrextended solution3,kbrextended solution4,kbrextended solution5,kbrextended solution6,kbrextended solution7,kbrextended solution8,kbrextended solution9,kbrextended solution10,kbrextended solution11,kbrextended solution12,kbrextended solution13,kbrextended solution14} and the influence of external magnetic fields on gravitational waves~\cite{kbrgw1,kbrgw2,kbrgw3}. Furthermore, an interesting and important finding is that null circular geodesics in the Kerr-BR spacetime are unstable~\cite{kbrchaos}, even though the black hole shadow does not exhibit non-integrability~\cite{kbrshadow3,kbrshadow4}.
On the other hand, chaotic orbits reshape the waveform, frequency spectrum, and energy distribution of extreme-mass-ratio inspiral gravitational waves, and imprint characteristic signals at resonant islands that can be identified by space-based gravitational wave detectors, thereby serving as a key observational window for probing general relativity and astrophysical environmental effects~\cite{chaosgw1,chaosgw2,chaosgw3,chaosgw4,chaosgw5,chaosgw6,chaosgw7,chaosgw8}.
The main purpose of this paper is to investigate the chaotic dynamics in the Kerr-BR black hole spacetime.

The organization of this work is as follows. In Sec. \ref{sec2}, we briefly review the Kerr-BR black hole spacetime and present the corresponding geodesic equations of timelike particles. In Sec. \ref{sec3}, we use the Poincar\'{e} section, maximum Lyapunov exponent, fast Lyapunov indicator (FLI), bifurcation diagrams and basins of attraction to investigate the chaotic motion of particles in the Kerr-BR black hole spacetime. Finally,
we present our conclusions and discussions in Sec. \ref{sec4}.

\section{GEODESIC MOTION OF TIMELIKE PARTICLES IN THE KERR-BR SPACETIME}\label{sec2}
\begin{figure}[ht]
\begin{center}
\includegraphics[width=15cm]{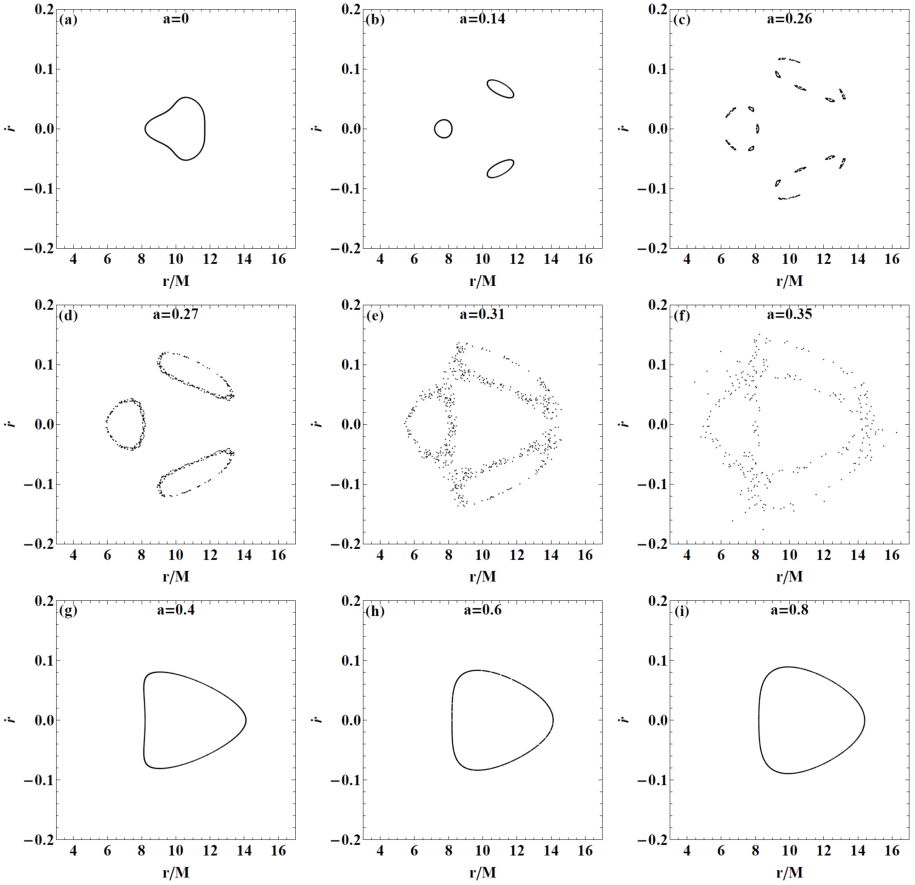}
\caption{The change of the Poincar\'{e} section at $\theta=\frac{\pi}{2}$ with the rotation parameter $a$ for the motion of a timelike particle around the Kerr-BR black hole with the fixed parameters $B = 0.01$, $M = 1$, $E = 0.96$, $L = 3M$ and the initial conditions ($r(0)=8.2, \theta(0) = \frac{\pi}{2}, \dot{r}(0) = 0$).}\label{section1}
\end{center}
\end{figure}
The Kerr-Bertotti-Robinson (Kerr-BR) spacetime describes an exact solution of a rotating black hole immersed in a uniform external electromagnetic field (typically a magnetic field). It can be regarded as a generalization of the Kerr black hole in a Bertotti-Robinson electromagnetic universe background. In Boyer-Lindquist (BL) coordinates with geometric units ($c = G = 1$), the Kerr-Bertotti-Robinson spacetime is described by the line element~\cite{kbrsolution1,kbrsolution2,kbrsolution3,kbrsolution4}
\begin{align}
ds^2 =& \frac{1}{\Omega^2} \left[ - \frac{Q}{\rho^2} (\mathrm{d}t - a \sin^2 \theta \, \mathrm{d}\varphi)^2 + \frac{\rho^2}{Q} \mathrm{d}r^2 + \frac{\rho^2}{P} \mathrm{d}\theta^2 + \frac{P}{\rho^2} \sin^2 \theta \left( a \, \mathrm{d}t - (r^2 + a^2) \mathrm{d}\varphi \right)^2 \right]\label{krmetric},
\end{align}
where
\begin{align}
\rho^{2}=r^{2}+a^{2}\cos^{2}\theta,P=1+B^{2}\Big{(}M^{2}\,\frac{I_{2}}{I_{1}^{2}}-a^{2}\Big{)}\cos^{2 }\theta,Q=\,\big{(}1+B^{2}r^{2}\big{)}\,\Delta,
\end{align}
\begin{align}
\Omega^{2}=\,\big{(}1+B^{2}r^{2}\big{)}-B^{2}\Delta\cos^{2}\theta,
\Delta=\Big{(}1-B^{2}M^{2}\,\frac{I_{2}}{I_{1}^{2}}\Big{)}r^{2}-2M \,\frac{I_{2}}{I_{1}}\,r+a^{2},
\end{align}
\begin{align}
I_{1}=1-\tfrac{1}{2}B^{2}a^{2}, I_{2}=1-B^{2}a^{2}.
\end{align}
The components of the metric in (\ref{krmetric}) can be expressed as
\begin{align}
g_{tt} = \frac{1}{\Omega^2 \rho^2} ( -Q + P a^2 \sin^2 \theta ),g_{t\varphi} = g_{\varphi t} = \frac{1}{\Omega^2 \rho^2} a \sin^2 \theta ( Q - P (r^2 + a^2) ),
\end{align}
\begin{align}
g_{rr} = \frac{1}{\Omega^2} \frac{\rho^2}{Q}, g_{\theta\theta} = \frac{1}{\Omega^2} \frac{\rho^2}{P}, g_{\varphi\varphi} = \frac{1}{\Omega^2 \rho^2} \sin^2 \theta \left( -Q a^2 \sin^2 \theta + P (r^2 + a^2)^2 \right).
\end{align}
The components of the inverse metric are
\begin{align}
g^{tt} &= -\frac{\Omega^2}{PQ\rho^2} \left[ P(r^2 + a^2)^2 - Qa^2 \sin^2 \theta \right], \quad g^{t\varphi} = g^{\varphi t} = \frac{\Omega^2 a \left( Q - P(r^2 + a^2) \right)}{PQ\rho^2}, \\[15pt]
g^{\varphi\varphi} &= \frac{\Omega^2 \left( Q - Pa^2 \sin^2 \theta \right)}{PQ\rho^2 \sin^2 \theta}, \quad g^{rr} = \frac{\Omega^2 Q}{\rho^2}, \quad g^{\theta\theta} = \frac{\Omega^2 P}{\rho^2}.
\end{align}
Here, $M$ denotes the mass of the black hole, $a$ is its rotation parameter and $B$ characterizes the magnetic field. When $B = 0$, the spacetime metric (\ref{krmetric}) reduces to the Kerr solution, when $M = 0$, it reduces to the Bertotti-Robinson metric, and when $a = 0$, it reduces to the Schwarzschild-Bertotti-Robinson metric.

The Lagrangian for a test particle moving in the rotating Kerr-BR spacetime is defined as
\begin{eqnarray}
\mathcal{L} &=& \frac{1}{2} g_{\mu\nu} \dot{x}^\mu \dot{x}^\nu = \frac{1}{2} \left( g_{tt} \dot{t}^2 + g_{rr} \dot{r}^2 + g_{\theta\theta} \dot{\theta}^2 + g_{\varphi\varphi} \dot{\varphi}^2 + 2g_{t\varphi} \dot{t} \dot{\varphi} \right), \label{Lagrangian}
\end{eqnarray}
where the dots denote derivatives with respect to the proper time $\tau$. This metric
possesses two conserved quantities, the energy $E$ and the angular momentum $L$, which can be
expressed as
\begin{align}
p_t &= g_{tt}\frac{dt}{d\tau} + g_{t\varphi}\frac{d\varphi}{d\tau} \equiv -E,
p_\varphi = g_{\varphi t}\frac{dt}{d\tau} + g_{\varphi\varphi}\frac{d\varphi}{d\tau} \equiv L. \label{eq:angular}
\end{align}
Making use of the Euler-Lagrangian equation, we obtain the equations of motion of the timelike particles
\begin{align}
\dot{t} = \frac{g_{\varphi\varphi}E + g_{t\varphi}L}{g_{t\varphi}^2 - g_{tt}g_{\varphi\varphi}},
\dot{\varphi} = -\frac{g_{t\varphi}E + g_{tt}L}{g_{t\varphi}^2 - g_{tt}g_{\varphi\varphi}},
\end{align}
and
\begin{align}
\ddot{r} = \frac{1}{2}g^{rr} \left( g_{tt,r}\dot{t}^2 - g_{rr,r}\dot{r}^2 + g_{\theta\theta,r}\dot{\theta}^2 + g_{\varphi\varphi,r}\dot{\varphi}^2 + 2g_{t\varphi,r}\dot{t}\dot{\varphi} - 2g_{rr,\theta}\dot{r}\dot{\theta} \right),\label{de1}\\
\ddot{\theta} = \frac{1}{2}g^{\theta\theta} \left( g_{tt,\theta}\dot{t}^2 + g_{rr,\theta}\dot{r}^2 - g_{\theta\theta,\theta}\dot{\theta}^2 + g_{\varphi\varphi,\theta}\dot{\varphi}^2 + 2g_{t\varphi,\theta}\dot{t}\dot{\varphi} - 2g_{\theta\theta,r}\dot{r}\dot{\theta} \right).\label{de2}
\end{align}
The four-velocity also satisfies the normalization condition
\begin{align}
h = g_{tt}\dot{t}^2 + g_{rr}\dot{r}^2 + g_{\theta\theta}\dot{\theta}^2 + g_{\varphi\varphi}\dot{\varphi}^2 + 2g_{t\varphi}\dot{t}\dot{\varphi} = -1.\label{carter}
\end{align}
It is well known that when $B=0$, the equations of motion (\ref{de1}), (\ref{de2}) and (\ref{carter}) allow separation of variables. However, no additional independent constants of motion besides the Carter constant have been found in the Kerr-BR black hole spacetime.
This indicates that the geodesic equations (\ref{de1}), (\ref{de2}) and (\ref{carter}) are expected to be non-integrable (non-separable). Therefore, the particle motion is highly likely to exhibit chaotic behavior. In the next section, we will investigate how the magnetic field parameter and the rotation parameter affect the phase space structure of the system.
\begin{figure}[ht]
\begin{center}
\includegraphics[width=15cm]{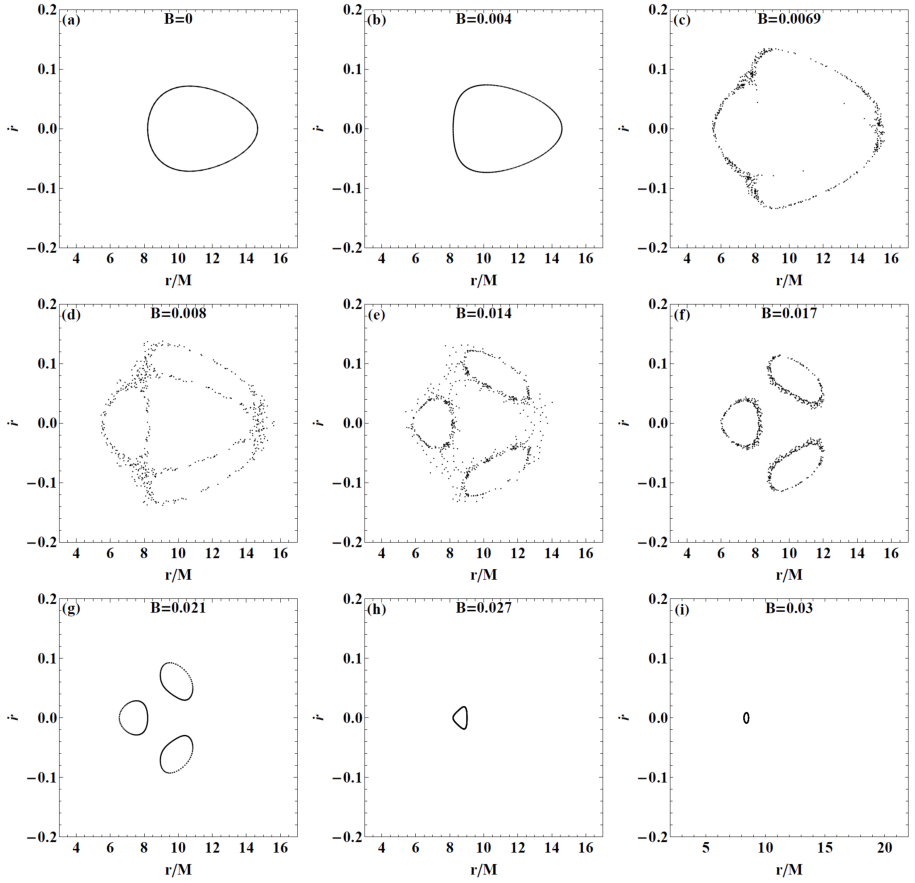}
\caption{The change of the Poincar\'{e} section at $\theta=\frac{\pi}{2}$  with the magnetic field $B$ for the motion of a timelike particle around the Kerr-BR black hole with the fixed parameters $a = 0.3$, $M = 1$, $E = 0.96$, $L = 3M$ and the initial conditions ($r(0)=8.2, \theta(0) = \frac{\pi}{2}, \dot{r}(0) = 0$).}\label{section2}
\end{center}
\end{figure}

\begin{figure}[ht]
\begin{center}
\includegraphics[width=15cm]{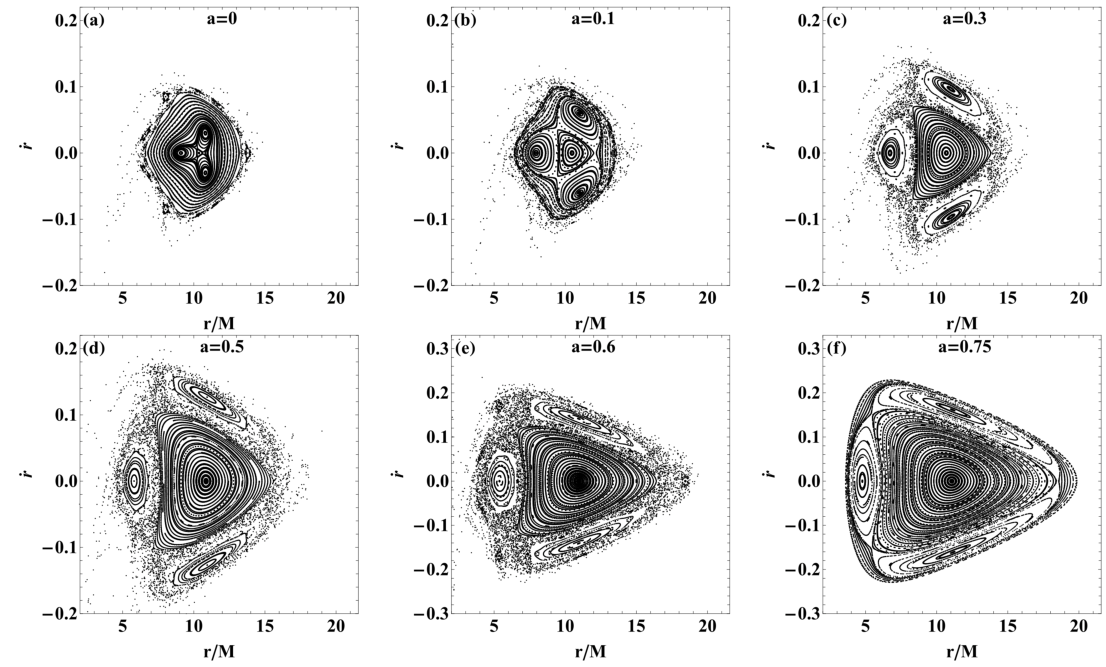}
\caption{The change of the Poincar\'{e} section at $\theta=\frac{\pi}{2}$  with the rotation parameter $a$ for the motion of particles around the Kerr-BR black hole. Here we set $B = 0.01$, $M = 1$, $E = 0.96$ and $L = 3M$.}\label{section3}
\end{center}
\end{figure}

\section{CHAOTIC PHENOMENON IN THE KERR-BR SPACETIME}\label{sec3}
Because chaotic dynamics are extremely sensitive to initial conditions, tiny numerical errors may generate spurious chaos. Consequently, fast and precise numerical methods are needed to distinguish chaotic behavior. In this paper, we numerically solve the timelike geodesic equations with the corrected fifth-order Runge-Kutta method~\cite{RungeKutta1,RungeKutta2,RungeKutta3,RungeKutta4}. This method corrects the velocity components ($\dot{r}$,$\dot{\theta}$) during numerical integration and projects the numerical deviations back along a least-squares shortest path, thereby efficiently suppressing long-term error growth and ensuring high numerical accuracy.
\begin{figure}[ht]
\begin{center}
\includegraphics[width=15cm]{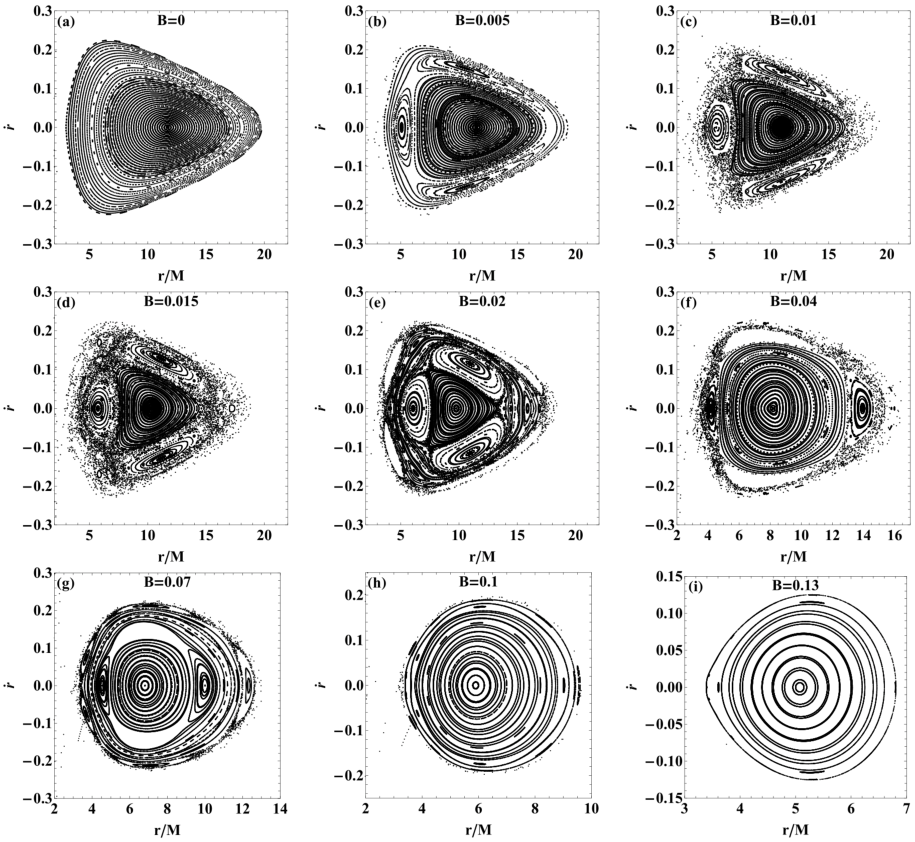}
\caption{The change of the Poincar\'{e} section at $\theta=\frac{\pi}{2}$  with the magnetic field parameter $B$ for the motion of particles around the Kerr-BR black hole. Here we set $a = 0.6$, $M = 1$, $E = 0.96$ and $L = 3M$.}\label{section4}
\end{center}
\end{figure}

We do not restrict the particle motion to the equatorial plane. In principle, the background parameters ($B$ and $a$) can vary independently, while the initial conditions of the timelike particle must satisfy the constraint equation (\ref{carter}). For concreteness, we set the black hole mass $M=1$, the particle's specific angular momentum to $L=3M$ and its specific energy to $E=0.96$.
\begin{figure}[ht]
\begin{center}
\includegraphics[width=15cm]{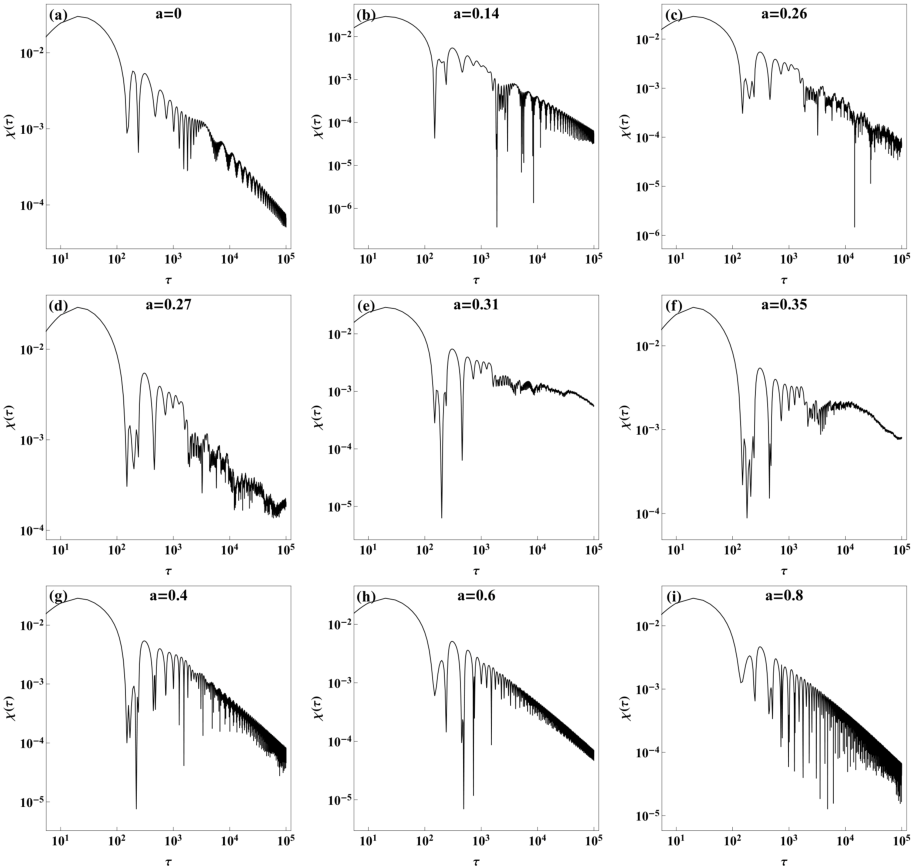}
\caption{The time evolution of the maximum Lyapunov exponents (MLE) with the rotation parameter $a$ for the motion of particles shown in Fig. \ref{section1}.}\label{MLE1}
\end{center}
\end{figure}
Moreover, our work mainly focuses on the weak magnetic field regime $0<B\ll1$. This is because stable bound orbits cease to exist when the external magnetic field in Kerr-BR spacetime becomes sufficiently strong. On the other hand, actual astrophysical observations indicate that even the strong magnetic fields near supermassive black holes at galactic centers have field strengths far below the characteristic scale $M^{-1}$~\cite{Magnetic1,Magnetic2}.
\begin{figure}[ht]
\begin{center}
\includegraphics[width=15cm]{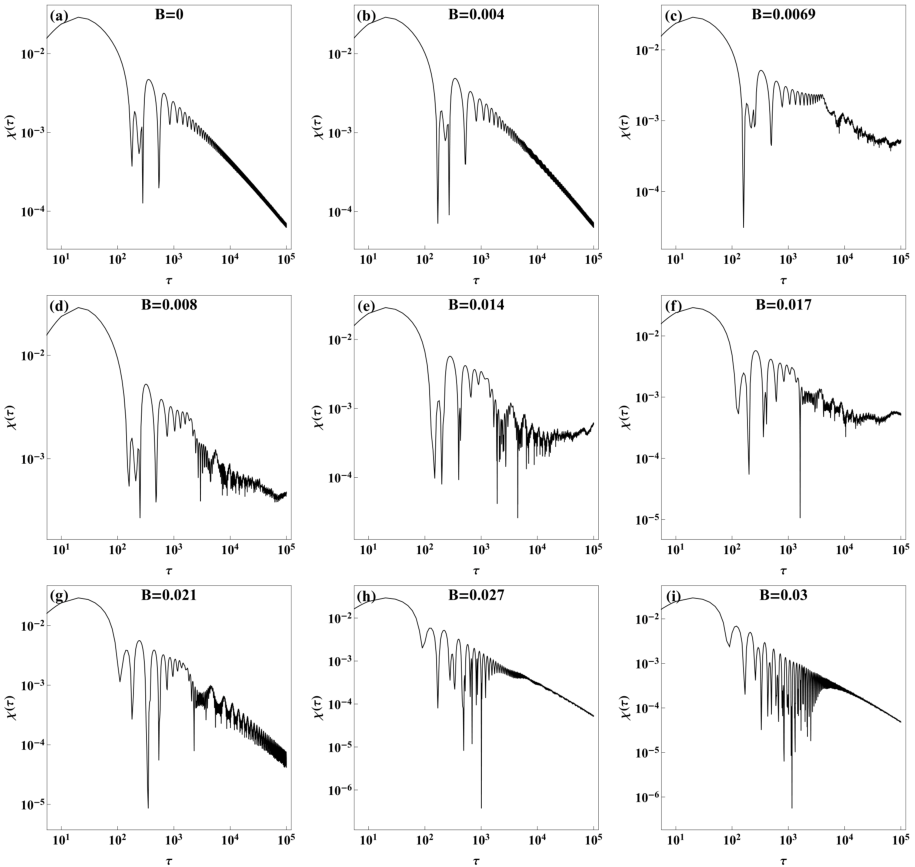}
\caption{The time evolution of the maximum Lyapunov exponents (MLE) with the magnetic field parameter $B$ for the motion of particles shown in Fig. \ref{section2}.}\label{MLE2}
\end{center}
\end{figure}

\subsection{Poincar\'{e} section}
The Poincar\'{e} section is one of the standard tools for studying chaotic orbits in
non-integrable Hamiltonian systems. It is constructed by the set of intersection points recorded each time an orbit crosses a codimension-one hypersurface in phase space in a specified direction. In the Poincar\'{e} section, regular motion appears as closed curves formed by discrete points, namely stable islands, whereas chaotic motion appears as densely distributed discrete points with no discernible pattern within a finite area, namely the chaotic sea. Motion crossing the boundary between the regular and chaotic regions is generally forbidden.
\begin{figure}[ht]
\begin{center}
\includegraphics[width=15cm]{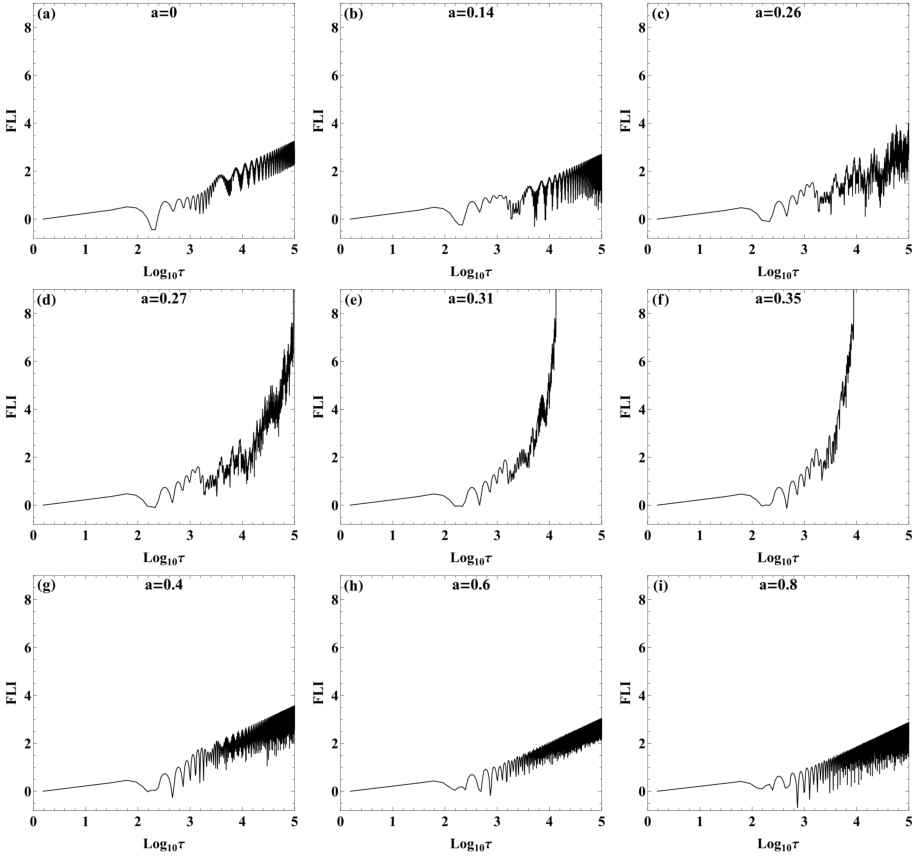}
\caption{Time evolution of the fast Lyapunov indicator (FLI) with the rotation parameter $a$ for the motion of particles shown in Fig. \ref{section1}.}\label{fli1}
\end{center}
\end{figure}
In Fig. \ref{section1}, Poincar\'{e} sections with $\theta=\frac{\pi}{2}$ on the plane
($r, \dot{r}$) for different rotation parameters are plotted for the motion of a timelike particle in the Kerr-BR black hole with a fixed magnetic field $B=0.01$ and the initial conditions {$r(0)=8.2, \theta(0) = \frac{\pi}{2}, \dot{r}(0) = 0$}. As the rotation parameter $a$ increases, the Kolmogorov-Arnold-Moser (KAM) tori corresponding to quasi-periodic trajectories in phase space evolve from a single torus into multiple tori, as shown in Figs. \ref{section1}(a)--\ref{section1}(c). When the rotation parameter exceeds a critical value ($a\approx0.27$), the KAM tori break down completely and the phase space becomes populated with discrete points, signaling the onset of chaos (see Figs.~\ref{section1}(d)--\ref{section1}(f)). However, as the rotation parameter continues to increase, the KAM tori re-emerge, indicating the disappearance of chaos and the return of the orbits to quasi-periodic motion, as shown in Figs. \ref{section1}(g)--\ref{section1}(i). Fig. \ref{section1} shows that as the rotation parameter $a$ increases, the KAM tori successively undergo proliferation, breakdown and re-emergence, meaning that the system returns to quasi-periodic motion after a transition to chaos.

We next consider the effect of the magnetic field parameter $B$ on the phase space dynamics in the Kerr-BR black hole spacetime.
Fig. \ref{section2} illustrates the variation of the phase-space structure in the Kerr-BR black hole spacetime as the magnetic field parameter $B$ increases.
When the parameter $B$ increases to a critical value ($B\approx0.0069$), the original single closed KAM torus breaks up and disperses into discrete points, signaling the onset of non-integrability and chaos in the system, as shown in Figs. \ref{section2}(a)--\ref{section2}(c). As the magnetic field $B$ continues to increase, the chaos gradually subsides and multiple closed KAM tori reappear in phase space, indicating that the system recovers quasi-periodic motion (see Figs.~\ref{section2}(d)--\ref{section2}(g)). With a further increase in magnetic field parameter $B$, the magnetic field exerts a stronger confining effect on the particle, and the multiple closed orbits in phase space gradually shrink and merge into a single and increasingly small KAM torus, as shown in Figs.~\ref{section2}(g)--\ref{section2}(i).
This indicates that parameter $B$ not only affects the non-integrability of the system, but also the global geometric structure of the allowed phase space. The combination of the magnetic field parameter $B$ and the rotation parameter $a$ provides richer physics for the motion of particles.

\begin{figure}[ht]
\begin{center}
\includegraphics[width=15cm]{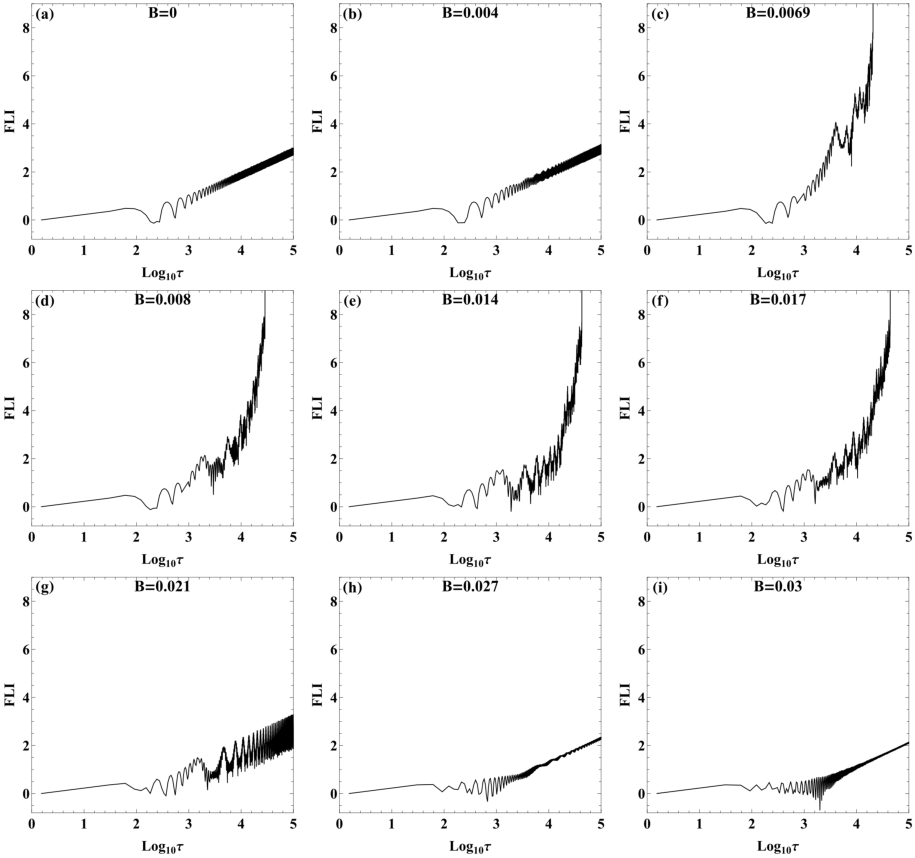}
\caption{Time evolution of the fast Lyapunov indicator (FLI) with the magnetic field parameter $B$ for the motion of particles shown in Fig. \ref{section2}.}\label{fli2}
\end{center}
\end{figure}
We next consider a larger set of particle trajectories. In Fig.~\ref{section3}, we plot the Poincar\'{e} sections for a larger set of trajectories around the Kerr-BR black hole with fixed $B=0.01$. We find that, as the parameter $a$ increases, the region of the chaotic sea, which composed of discrete points in the phase space continuously expands and gradually spreads into the regions between different stable islands. However, as $a$ increases further, the chaotic orbits gradually diminish and the system returns to an integrable quasi-periodic state. It is worth noting that when $a=0$, chaotic motion still exists in this black hole spacetime, as shown in Fig. \ref{section3}(a), which is consistent with the results in the Schwarzschild-Bertotti-Robinson black hole spacetime~\cite{chaos7}.
When the rotation parameter is fixed at $a=0.6$, as the magnetic field parameter increases, some KAM tori in the phase space of the Kerr-BR black hole spacetime gradually break up and evolve into discrete point structures, indicating a transition of the system from regular motion to chaotic motion. However, as the magnetic field parameter $B$ increases further, the chaotic orbits gradually diminish and the system ultimately returns to a quasi-periodic integrable regime, as shown in Fig.~\ref{section4}. Compared with the phase space structure of a single particle, chaotic and regular orbits can coexist simultaneously in the multi-particle phase space.
\begin{figure}[ht]
\begin{center}
\includegraphics[width=15cm]{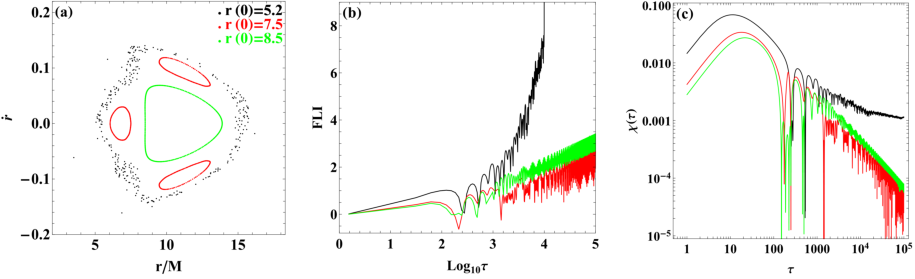}
\caption{(a) Poincar\'{e} sections for three representative orbits with initial radial positions $r(0) = 5.2$ (black), $7.5$ (red) and $8.5$ (green). The background parameters are set to $a = 0.3$ and $B = 0.008$. (b) The evolution of the corresponding FLI as a function of $\log_{10}\tau$. (c) The evolution of the corresponding MLE as a function of the proper time $\tau$.}\label{section5}
\end{center}
\end{figure}

\subsection{Lyapunov Exponents}
In this paper, we primarily employ two quantitative indicators to characterize the divergence of neighboring trajectories. The first one is the maximum Lyapunov exponent (MLE)~\cite{CLE1,CLE2,CLE3,CLE4}, which describes the growth or decline rate of the deviation vector between two nearby trajectories, thereby reflecting whether the motion exhibits sensitive dependence on initial conditions. In general relativity, the maximum Lyapunov exponent is defined as
\begin{align}
\chi(\tau) = \lim_{\tau \to \infty} \frac{1}{\tau} \ln \frac{|d(\tau)|}{d(0)},
\end{align}
where the length $|d(\tau)|\equiv\sqrt{\left| g_{\mu\nu} \Delta x^\mu \Delta x^\nu \right|}$ represents the proper distance between two nearby trajectories and $\Delta X^{\alpha}(\tau)$ is the deviation vector between two nearby trajectories at proper time $\tau$. We set $d(0) = 1\times10^{-8}$ and plot the MLE on a log-log scale.
For regular motion, $\chi(\tau)$ decreases with a constant negative slope and tends to zero, whereas for chaotic motion its slope exhibits an inflection point where it approaches $0$ and then converges to a positive value. In Fig.~\ref{MLE1}, we present the variation of $\chi(\tau)$ for different values of the rotation parameter $a$ for the selected initial orbit shown in Fig.~\ref{section1}. As shown in Fig.~\ref{MLE1}, when $\chi(\tau)$ decays with a constant negative slope and tends to zero, the corresponding particle orbits in the Poincar\'{e} section of Fig.~\ref{section1} are regular. In contrast, when the slope of $\chi(\tau)$ exhibits an inflection point near $0$ and converges to a positive value, the corresponding Poincar\'{e} section exhibits chaotic motion. Moreover, a similar correspondence is observed between the evolution of $\chi(\tau)$ in Fig.~\ref{MLE2} and the dynamics of the Poincar\'{e} section in Fig.~\ref{section2}. These findings indicate that our calculation of the MLE in the Kerr-BR black hole spacetime is consistent with theoretical expectations.
\begin{figure}[ht]
\begin{center}
\includegraphics[width=15cm]{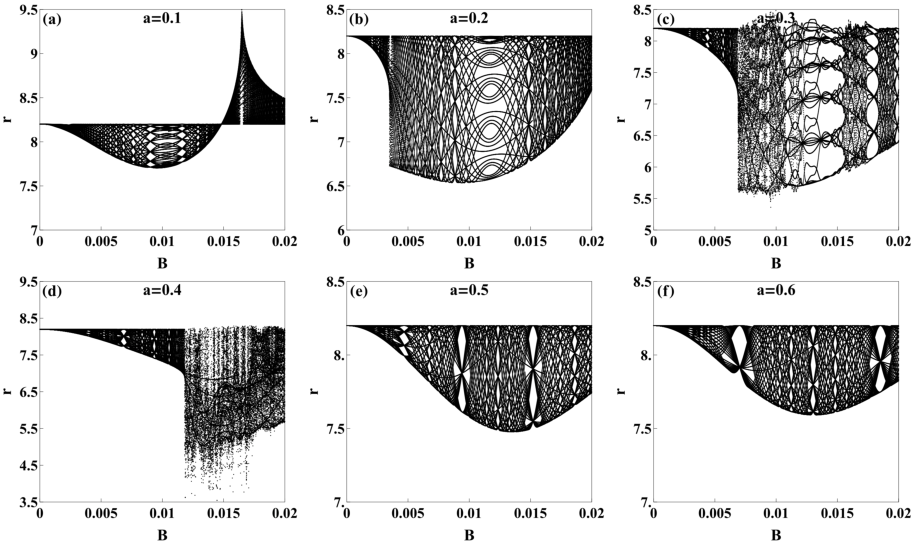}
\caption{Bifurcation diagrams of the radial coordinate $r$ with the magnetic field parameter $B$ for different values of the rotation parameter $a$ in the Kerr-BR black hole spacetime. The constants of motion are $E = 0.96$ and $L = 3.0M$, with initial conditions $r(0) = 8.2, \dot{r}(0) = 0$ and $\theta(0) = \pi/2$.}\label{bif1}
\end{center}
\end{figure}

In general, the convergence of the MLE is relatively slow, particularly for weakly chaotic orbits, which often require exceptionally long integration times. Therefore, we introduce the fast Lyapunov indicator (FLI), which is faster and more  efficient to identify regular and chaotic motion~\cite{CLE3,CLE4,FLI1,FLI2,FLI3}.
\begin{align}
\mathrm{FLI}(\tau) = -\kappa[1 + \log_{10} d(0)] + \log_{10} \frac{|d(\tau)|}{|d(0)|},
\end{align}
where $\kappa$ is the renormalization factor, which aims to prevent numerical saturation caused by the rapid separation of two neighboring trajectories. Whenever $d(\tau) = 1$, we reset the value of $d(\tau)$ to its initial value $d(0)$ and the value of $\kappa$ is increased by one. The FLI grows exponentially with time for chaotic orbit and grows algebraically for regular or periodic orbit. This significant difference makes it one of the important and effective tools for diagnosing chaos. In Fig. \ref{fli1}, we plot the FLI with the different rotation parameters $a$ for the selected initial orbit presented in Fig. \ref{section1}.
Fig. \ref{fli1} shows that the the FLI curves corresponding to the chaotic orbits in Fig. \ref{section1} exhibit the exponential growth with the increase of $\tau$, whereas the FLI corresponding to the regular orbit increase noticeably more slowly. Moreover, the FLI for the chaotic orbit in Fig.~\ref{section2} also grows significantly faster than that for the regular orbits, as shown in Fig.~\ref{fli2}. These results indicate that the FLI can be used to diagnose chaotic orbits in the Kerr-BR black hole spacetime.
\begin{figure}[ht]
\begin{center}
\includegraphics[width=15cm]{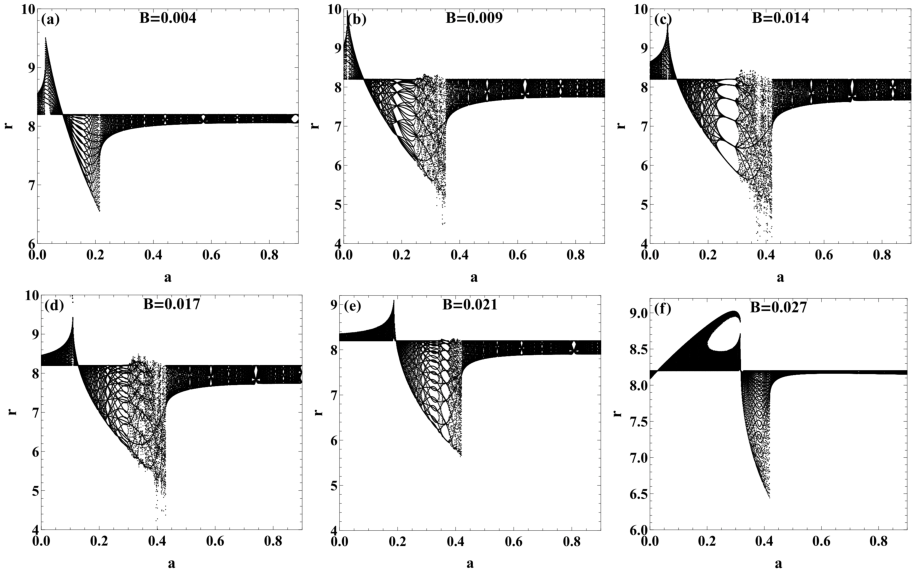}
\caption{Bifurcation diagrams of the radial coordinate $r$ with the rotation parameter $a$ for different values of the magnetic field parameter $B$ in the Kerr-BR black hole spacetime. The constants of motion are $E = 0.96$ and $L = 3.0M$, with initial conditions $r(0) = 8.2, \dot{r}(0) = 0$ and $\theta(0) = \pi/2$.}\label{bif2}
\end{center}
\end{figure}

To further verify the reliability of the various chaos criteria mentioned above, we investigated the MLE and FLI under different initial conditions on the same Poincar\'{e} section. Fig. \ref{section5} shows the Poincar\'{e} section together with the corresponding MLE and FLI for three orbits. These three orbits have the same global parameters but different initial positions: $r(0)=5.2$ (black), $7.5$ (red), and $8.5$ (green). The background parameters are set to $B = 0.008$ and $a = 0.3$. Fig. \ref{section5}(a) shows their different dynamical behavior on the Poincar\'{e} section. The region formed by the black discrete points is the chaotic sea, indicating chaotic orbits. The red orbit is composed of three secondary KAM tori belonging to the same island chain, which is associated with the $1/3$ resonance. The green orbit is regular and remains confined to a single invariant torus. Fig. \ref{section5}(b) shows that the FLI of the chaotic orbit grows much faster than that of regular orbits. For the MLE, we find that the MLE of the chaotic orbit converges to a certain positive value as time approaches $10^5$, while that of regular orbits tends to $0$, as shown in Fig.~\ref{section5}(c). Fig.~ \ref{section5} further confirms the effectiveness and reliability of FLI and MLE in diagnosing chaotic motion in the Kerr-BR black hole spacetime.
\begin{figure}[ht]
\begin{center}
\includegraphics[width=15cm]{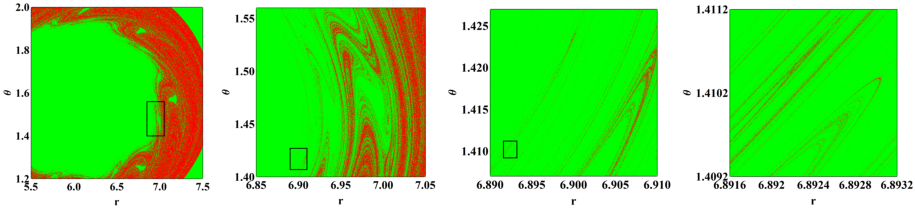}
\caption{The fractal basins of attraction for the motion of timelike particles around the Kerr-BR black hole spacetimes. Here we set $E = 0.96$, $L = 3.0M$, $a = 0.5$ and $B = 0.01$.}\label{fractal}
\end{center}
\end{figure}

\subsection{Bifurcation diagram}
To explore the parameter regions where chaos occurs in the Kerr-BR black hole spacetime, this section introduces the bifurcation diagram. Bifurcation diagrams provide a global picture of how the dynamical behavior changes with a given parameter and can be used to identify regions in parameter space where chaos may occur. Regular regions appear as smooth branches in the bifurcation diagram, corresponding to stable periodic or quasi-periodic motion, whereas dense and irregular point distributions indicate that the system is in a state of chaotic dynamics.
The disappearance of branches means that no stable bounded orbit exists under the selected parameters and initial conditions.

In order to examine the effects of the magnetic field parameter $B$ on the bifurcation diagram, we present the change of the bifurcation with the parameter $B$ for different values of the rotation parameter $a$ in Fig. \ref{bif1}. We find that when the rotation parameter $a\leq0.2$, only smooth branches exist in the bifurcation diagram, indicating that the system is regular and integrable, as shown in Figs. \ref{bif1}(a) and \ref{bif1}(b). As the rotation parameter increases, discrete and irregular points appear in the bifurcation diagram, implying the emergence of chaos in the corresponding parameter space, as shown in Figs. \ref{bif1}(c) and \ref{bif1}(d). However, as the rotation parameter further increases, these discrete and irregular points disappear and the bifurcation diagram becomes composed entirely of smooth branches again, indicating that the system returns to a regular and integrable state, as shown in Fig. \ref{bif1}(e) and \ref{bif1}(f). These results correspond well with the appearance of chaos in the Poincar\'{e} section shown in Fig. \ref{section1}. For example, in Fig. \ref{bif1}(d), although the bifurcation diagram contains discrete points that usually correspond to chaos, the bifurcation diagram for $B=0.01$ exhibits a smooth branch structure, and the corresponding Poincar\'{e} section under the same parameters corresponds to regular motion (see Fig. \ref{section1}(g)).

Fig. \ref{bif2} shows the change of the bifurcation with the rotation parameter $a$ for different values of the magnetic field parameter $B$. In Fig. \ref{bif2}, we find that as the magnetic field parameter $B$ increases, discrete points appear in the bifurcation diagram, indicating that chaotic motion occurs in the corresponding parameter region. However, as
$B$ increases further, the discrete points gradually disappear and the bifurcation diagram is again composed of smooth branches, indicating that the system returns to a regular and integrable state. The bifurcation diagrams in Figs. \ref{bif1} and \ref{bif2} clearly confirm the previous results.

\subsection{Basins of attraction}
Strange attractors of chaotic systems in phase space typically exhibit infinitely hierarchical and self-similar geometric features and this complex structure is essentially a fractal.
Therefore, fractal geometry provides a crucial mathematical tool for quantitatively characterizing the complexity of chaotic motion. Chaos and fractals, respectively, reveal the essential characteristics of nonlinear systems from the two dimensions of dynamical behavior and spatial geometric morphology. In Fig. \ref{fractal}, we plot the basins of attraction in a large subset of phase space for particles in the Kerr-BR black hole spacetime, where the initial conditions correspond to the points in these panels, $\dot{r}=0$ and $\dot{\theta}$
given by the constraint Eq. (\ref{carter}), i.e., $h = -1$. The red points represent particles that fall into the black hole, blue points denote particles that escape radially to spatial infinity, and green points correspond to particles that oscillate around the black hole.
Specifically, particles are considered captured when $r \leq r_+$,
escaped when $r \geq 100 r_+$, and green points correspond to trajectories that are neither captured nor escaped after $100,000$ iterations. As shown in Fig. \ref{fractal}, the basin boundaries of the attractors exhibit self-similar fractal structures, indicating chaotic motion of timelike particles around the Kerr-BR black hole.

\section{SUMMARY}\label{sec4}
In this paper, we have investigated the chaotic motion of timelike particles in the Kerr-Bertotti-Robinson black hole spacetime, which describes a rotating black hole immersed in a uniform Bertotti-Robinson electromagnetic field. Since no other independent constants of motion analogous to the Carter constant besides the energy and angular momentum have been found in this spacetime, the timelike geodesic equations are expected to be non-integrable, and the particle motion may exhibit chaotic behavior. By employing the Poincar\'{e} section, the maximum Lyapunov exponent, the fast Lyapunov indicator, bifurcation diagrams, and basins of attraction, we have systematically analyzed how the rotation parameter $a$ and the electromagnetic field parameter $B$ affect the phase-space structure and the onset of chaos.

Our results show that the external electromagnetic field indeed destroys the integrability of the geodesic equations in the Kerr black hole spacetime, thereby leading to the emergence of chaos. Although both the rotation parameter and the magnetic field parameter significantly affect the nonlinear dynamics of the particle, their effects on the onset of chaos do not manifest as monotonic suppression or enhancement. For a fixed magnetic field parameter $B=0.01$, as the rotation parameter $a$ increases, the chaotic sea on the Poincar\'{e} section first expands, then decreases and eventually vanishes completely. For a fixed rotation parameter $a=0.6$, the chaotic sea on the Poincar\'{e} section first expands, then shrinks, and eventually disappears as $B$ increases. The dynamical behavior of the latter is consistent with the change of phase space chaos for test scalar particles coupled to the Einstein tensor in the Schwarzschild-Melvin black hole spacetime~\cite{scalar1}. When $a = 0$, chaotic motion still exists in the Kerr-BR black hole spacetime, which is consistent with the results for Schwarzschild-Bertotti-Robinson spacetime~\cite{chaos7}.

The diagnostic results from the maximum Lyapunov exponent and the fast Lyapunov indicator are consistent with the Poincar\'{e} section analysis.
For regular orbits, the MLE tends to zero and the FLI grows algebraically.
For chaotic orbits, the MLE exhibits a turning point and tends to a positive value, while the FLI grows exponentially.
We also use bifurcation diagrams further to reveal the complex transitions between regular and chaotic motion in the Kerr-BR black hole spacetime, and discover a self-similar fractal structure at the boundaries of the basins of attraction. These results reveal the complex interplay among rotation, external electromagnetic fields, and nonlinear dynamics in the strong-field gravity background, indicating that the Kerr-BR black hole can serve as a theoretical platform for studying chaotic particle motion in more realistic astrophysical environments.

\section{\bf Acknowledgments}
This work was supported by the Science Foundation of the Scientific Research Fund
of Hunan Provincial Education Department under Grant No. 24C0347; National Natural Science Foundation of China under Grant Nos. 12675066, 12275078, 11875026, 12035005,
2020YFC2201400 and the innovative research group of Hunan Province under Grant No. 2024JJ1006.

\end{document}